\documentclass[11pt,a4paper]{article}

\usepackage[utf8]{inputenc}
\usepackage[T1]{fontenc}
\usepackage{geometry}
\usepackage{amsmath,amssymb,amsthm,mathtools}
\usepackage{booktabs}
\usepackage{graphicx}
\usepackage{tikz}
\usetikzlibrary{arrows.meta,positioning,calc}
\usepackage{hyperref}

\newtheorem{theorem}{Theorem}[section]

\theoremstyle{definition}

\newtheorem{example}[theorem]{Example}

\newcommand{\R}{\mathbb{R}}
\newcommand{\C}{\mathbb{C}}
\newcommand{\cA}{\mathcal{A}}
\newcommand{\cH}{\mathcal{H}}
\newcommand{\cK}{\mathcal{K}}
\newcommand{\cL}{\mathcal{L}}
\newcommand{\cG}{\mathcal{G}}
\newcommand{\norm}[1]{\left\lVert #1 \right\rVert}
\newcommand{\abs}[1]{\left\lvert #1 \right\rvert}

\title{\textbf{An Engineering Atlas of Hybrid Dirac Spectra:\\
Uniform Operator-Algebraic Analysis of Continuous, Discrete, and Logic Subsystems}}
\author{Richard H. Sherman\\
\small Independent Researcher, Keller, Texas, USA}
\date{}

\begin{document}
\maketitle

\begin{abstract}
Hybrid dynamical systems couple fundamentally heterogeneous mathematical paradigms: smooth ordinary differential equations ($S_1$), finite-state automata and max-plus event transitions ($S_2$), continuous threshold logic ($L_{\mathrm{cont}}$), discrete finite-state schedulers ($C_{\mathrm{disc}}$), and continuous feedback controllers ($C_{\mathrm{cont}}$). Classical verification workflows analyze these subsystems offline using disconnected tools—Boolean logic and event graphs for discrete layers, and linear matrix inequalities (LMIs), Pontryagin's Maximum Principle (PMP), or Hamilton--Jacobi--Isaacs (HJI) equations for continuous layers. In this paper, we provide a unified, engineering-oriented framework that embeds the entire closed-loop hybrid architecture into a single Connes spectral triple $(\cA, \cH, D)$—a geometric correspondence that Connes interprets as a \emph{shape spectrum}. By lifting state-space and logic observables via Koopman and Perron--Frobenius operators and realizing them concretely on a spinor-doubled Hilbert space through the Gelfand--Naimark--Segal (GNS) construction, we show that the eigenvalue spectrum $\operatorname{spec}(D)$ serves as a single common currency across continuous flows, discrete mode jumps, and quantitative logic. Furthermore, we demonstrate why Connes' spectral distance $d_D(z_1, z_2)$ survives fractured trajectories across guard resets and caustics where classical path metrics fail, providing control engineers with a spectral root-locus diagnostic for hybrid systems. We illustrate this spectral atlas on a 6D Koopman-lifted, 4-mode Barkour quadruped reach-avoid benchmark.
\end{abstract}

% ==============================================================================
\section{Introduction}
% ==============================================================================

Existing methodologies in hybrid systems theory \cite{BranickyBorkarMitter1998} rely on compartmentalized verification procedures. Discrete event dynamics—modeled via finite-state machines, Boolean logic, ladder diagrams, event graphs, or max-plus algebras—are typically validated offline using automata-theoretic or combinatorial methods. Conversely, continuous-time subsystems are analyzed and optimized using convex linear matrix inequalities (LMIs) when linear, or Pontryagin's Maximum Principle (PMP) and Hamilton--Jacobi--Isaacs (HJI) partial differential equations \cite{Ishii1985, FlemingSouganidis1989, BarlesChasseigne2024} when nonlinear.

While effective within individual domains, this compartmentalization leaves two fundamental questions open for cyber-physical control engineering:
\begin{enumerate}
    \item How can a closed-loop hybrid system—comprising continuous dynamics, discrete automata, and threshold logic—be described, analyzed, and verified as a \emph{single} mathematical object?
    \item What does it mean rigorously for two distinct hybrid representations (such as an ODE-based PMP characteristic lift and a PDE-based HJI dynamic programming formulation) to be \emph{equivalent}?
\end{enumerate}

To answer these questions without requiring specialized background in noncommutative geometry \cite{Connes1994, ConnesMoscovici1995}, we develop an engineering atlas of hybrid Dirac spectra. Rather than presenting abstract axioms in isolation, we inspect the eigenvalue spectrum $\operatorname{spec}(D)$ of each hybrid subsystem one block at a time, comparing its spectral signature before and after operator lifting.

\subsection{The Hybrid Interconnection Architecture}

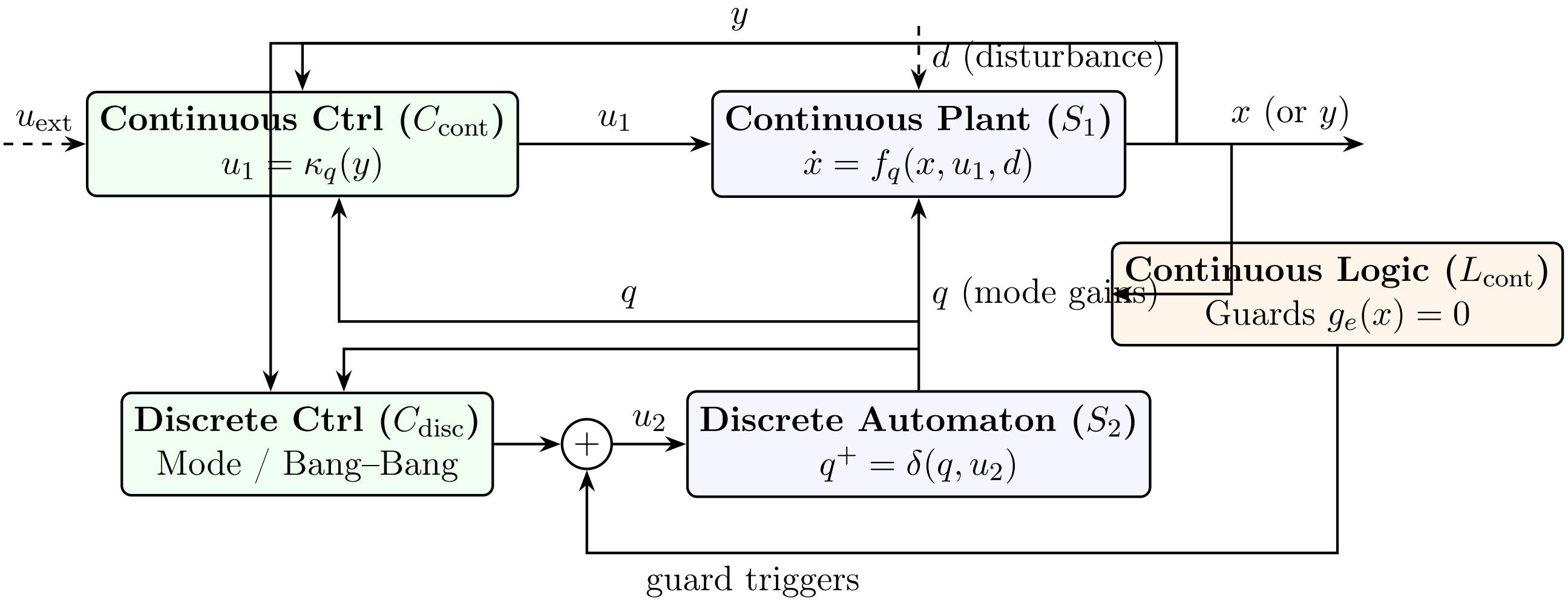
\begin{figure}[htbp]
\centering
\begin{tikzpicture}[
    >=Stealth,
    node distance=1.3cm and 1.7cm,
    block/.style={draw, rounded corners=3pt, thick, minimum width=2.7cm, minimum height=1.15cm, align=center, fill=blue!4},
    logic/.style={draw, rounded corners=3pt, thick, minimum width=2.7cm, minimum height=1.05cm, align=center, fill=orange!8},
    ctrl/.style={draw, rounded corners=3pt, thick, minimum width=2.7cm, minimum height=1.05cm, align=center, fill=green!6},
    sum/.style={draw, circle, thick, inner sep=1.5pt, fill=white},
    line/.style={->, thick}
]

\node[block] (S1) {\textbf{Continuous Plant ($S_1$)}\\ $\dot{x} = f_q(x, u_1, d)$};
\node[block, below=2.1cm of S1] (S2) {\textbf{Discrete Automaton ($S_2$)}\\ $q^+ = \delta(q, u_2)$};
\node[logic, right=2.1cm of $(S1)!0.5!(S2)$] (Lcont) {\textbf{Continuous Logic ($L_{\mathrm{cont}}$)}\\ Guards $g_e(x) = 0$};
\node[ctrl, left=2.1cm of S1] (Ccont) {\textbf{Continuous Ctrl ($C_{\mathrm{cont}}$)}\\ $u_1 = \kappa_q(y)$};
\node[ctrl, left=2.1cm of S2] (Cdisc) {\textbf{Discrete Ctrl ($C_{\mathrm{disc}}$)}\\ Mode / Bang--Bang};
\node[sum, left=0.8cm of S2] (u2sum) {$+$};

% Signals
\draw[line] (Ccont.east) -- node[above] {$u_1$} (S1.west);
\draw[line] (S1.east) -- ++(2.6,0) coordinate (xout) node[above left] {$x$ (or $y$)};
\draw[line] ($(S1.east)+(1.15,0)$) |- (Lcont.west);
\draw[line] ($(S1.east)+(0.55,0)$) -- ++(0,1.1) -| (Ccont.north) node[pos=0.25, above] {$y$};
\draw[line] ($(S1.east)+(0.55,0)$) -- ++(0,1.1) -| ($(Cdisc.north)+(-0.4,0)$);
\draw[line] (Lcont.south) |- ($(S2.south)+(0,-0.6)$) -| (u2sum.south) node[pos=0.25, below] {guard triggers};
\draw[line] (Cdisc.east) -- (u2sum.west);
\draw[line] (u2sum.east) -- node[above] {$u_2$} (S2.west);
\draw[line] (S2.north) -- node[right] {$q$ (mode gains)} (S1.south);
\draw[line] ($(S2.north)+(0,0.75)$) -| ($(Ccont.south)+(0.4,0)$) node[pos=0.25, above] {$q$};
\draw[line] ($(S2.north)+(0,0.45)$) -| ($(Cdisc.north)+(0.4,0)$);
\draw[line, dashed] ($(S1.north)+(0,0.7)$) -- node[right] {$d$ (disturbance)} (S1.north);
\draw[line, dashed] ($(Ccont.west)+(-0.9,0)$) -- node[above] {$u_{\mathrm{ext}}$} (Ccont.west);

\end{tikzpicture}
\caption{Closed-loop hybrid system architecture decomposed into continuous plant $S_1$, discrete automaton $S_2$, continuous logic $L_{\mathrm{cont}}$, continuous controller $C_{\mathrm{cont}}$, and discrete controller $C_{\mathrm{disc}}$, with external input $u_{\mathrm{ext}}$ and output $x$ (or $y$).}
\label{fig:hybrid_block_diagram}
\end{figure}

Consider a general closed-loop hybrid control system with external input $u_{\mathrm{ext}}$ and measured output $y = h(x, q)$ (or full state output $x$), decomposed into five interacting subsystems as illustrated in Figure~\ref{fig:hybrid_block_diagram}:
\begin{enumerate}
    \item \textbf{Continuous Plant ($S_1$):} Evolves the continuous state $x(t) \in X_q \subseteq \R^n$ via $\dot{x} = f_q(x, u_1, d)$, parameterized by the active discrete mode $q \in Q$ received from $S_2$, continuous control $u_1$, and disturbance $d$.
    \item \textbf{Continuous Logic / Guard Evaluator ($L_{\mathrm{cont}}$):} Evaluates quantitative threshold predicates $g_e(x) \ge 0$ (such as Signal Temporal Logic robustness margins or guard surfaces $g_e(x) = 0$) and outputs switching triggers into the discrete input channel $u_2$.
    \item \textbf{Discrete Automaton ($S_2$):} Updates the discrete mode $q \in Q = \{q_1, \dots, q_m\}$ via $q^+ = \delta(q, u_2)$, routing the active mode $q$ back into $S_1$ and triggering state resets $x^+ = R(e, x^-)$ across directed transition edges $e = (q_i, q_j) \in E$.
    \item \textbf{Discrete Controller ($C_{\mathrm{disc}}$):} Computes discrete mode-scheduling and bang--bang switching commands $u_2 \in U_{\mathrm{disc}}$ from $(q, y)$.
    \item \textbf{Continuous Controller ($C_{\mathrm{cont}}$):} Computes continuous feedback laws $u_1 = \kappa_q(y) \in U_{\mathrm{cont}}$ stabilizing the continuous dynamics within mode $q$.
\end{enumerate}

% ==============================================================================
\section{Uniform Analysis via Connes Spectral Triples}
% ==============================================================================

To analyze all five blocks in Figure~\ref{fig:hybrid_block_diagram} simultaneously, we map the hybrid system into a \textbf{$C^*$-algebra}—an algebra of bounded linear operators equipped with a norm $\norm{\cdot}_{\mathrm{op}}$ and an involution operation $T \mapsto T^*$ (generalizing the conjugate transpose of a matrix)—together with a Hilbert space $\cH$ and a self-adjoint Dirac operator $D$.

\subsection{The Correspondence Principle: Shape Spectra, Koopman, and GNS}

\begin{figure}[htbp]
\centering
\begin{tikzpicture}[
    >=Stealth,
    tier/.style={draw, rounded corners=4pt, thick, minimum width=6.4cm, minimum height=1.25cm, align=center},
    line/.style={->, thick}
]

\node[tier, fill=purple!6] (Top) {\textbf{Upper Tier: Connes Spectral Triple $\langle \cA, \cH, D \rangle$}\\
Shape Spectrum $\operatorname{spec}(D) \subset \R$ \& Connes Metric $d_D(z_1, z_2)$};

\node[tier, fill=blue!5, below=2.1cm of Top] (Bottom) {\textbf{Lower Tier: Ground-Floor Hybrid System}\\
Inputs $u \;\longrightarrow\; \text{Hybrid System } (S_1, S_2, L_{\mathrm{cont}}, C_{\mathrm{cont}}, C_{\mathrm{disc}}) \;\longrightarrow\; \text{Outputs } y$};

% External u and y on bottom block
\draw[line] ($(Bottom.west)+(-1.2,0)$) -- node[above] {$u$} (Bottom.west);
\draw[line] (Bottom.east) -- node[above] {$y$} ($(Bottom.east)+(1.2,0)$);

% Upward Lift Arrows
\draw[line] ($(Bottom.north)+(-1.4,0)$) -- node[left, align=right] {\textbf{Operator Lift}\\ $\cK^t / \mathcal{P}^t$ (Koopman / PF)} ($(Top.south)+(-1.4,0)$);

% Downward Realization / Projection Arrows
\draw[line] ($(Top.south)+(1.4,0)$) -- node[right, align=left] {\textbf{Realization \& Projection}\\ GNS Construction / $\mathbb{E}_{\mathrm{trop}}$} ($(Bottom.north)+(1.4,0)$);

\end{tikzpicture}
\caption{Two-tier correspondence diagram: the ground-floor hybrid system $(u \to \text{System} \to y)$ lifts via Koopman ($\cK^t$) and Perron--Frobenius ($\mathcal{P}^t$) operators to the Connes shape spectrum $\langle \cA, \cH, D \rangle$, while the GNS construction and tropical expectation project operator spectra back into concrete physical states and safety bounds.}
\label{fig:lifting_correspondence}
\end{figure}
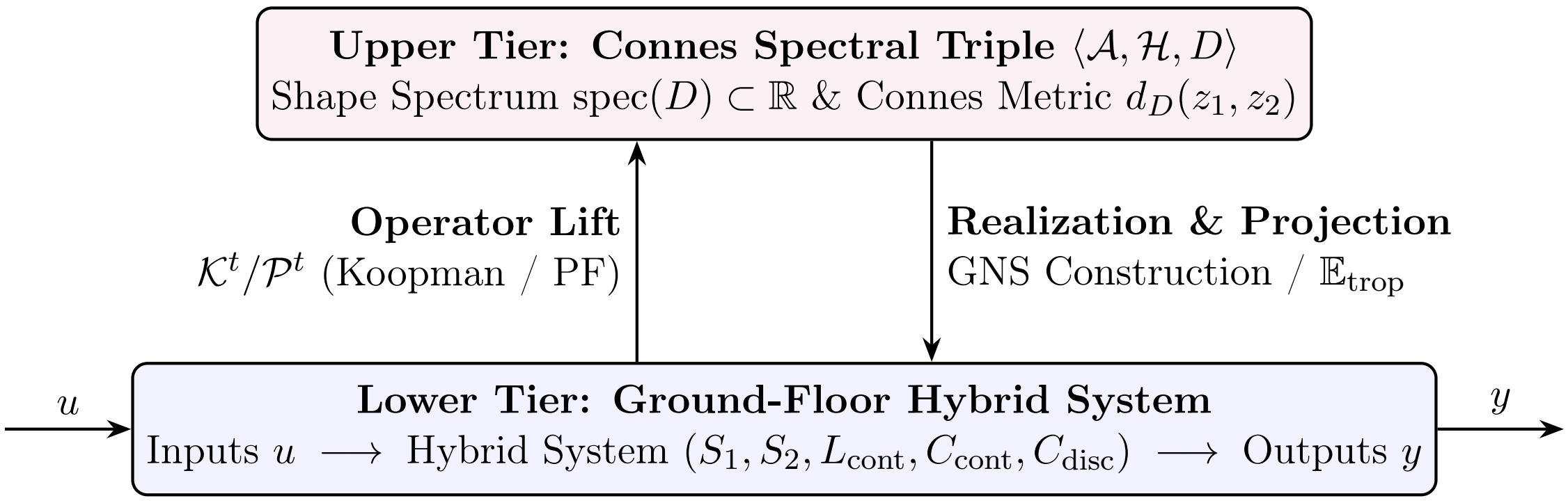

In our framework, we construct a mathematical \emph{correspondence} between a hybrid dynamical system on the ground floor and a Connes spectral triple $\langle \cA, \cH, D \rangle$ upstairs via an operator lift followed by a concrete Hilbert-space realization (Figure~\ref{fig:lifting_correspondence}).
The idea of analyzing a space or dynamical system via an integral transform arising from a geometric correspondence has deep historical roots: the Fourier transform arises from the correspondence $(x, \xi) \in \R^n \times \R^n$ given by the oscillatory kernel $e^{2\pi i x \cdot \xi}$; the Radon transform arises from the incidence correspondence between points and hyperplanes in projective space; and in algebraic geometry, Poincar\'e's work on integral transforms on abelian varieties foreshadowed the Fourier--Mukai formalism \cite{Mukai1981}. This unifying perspective shows how kernels, once interpreted as geometric correspondences, bridge algebraic, analytic, and categorical worlds. In noncommutative geometry, Connes terms the resulting triple $\langle \cA, \cH, D \rangle$ a \textbf{shape spectrum} \cite{Connes1994, ConnesMoscovici1995} because the eigenvalues of $D$ reconstruct the metric and topological geometry of singular or fractured spaces.

\subsubsection{Lifting via Koopman and Perron--Frobenius Operators}
Instead of tracking nonlinear trajectories $x(t)$ directly in $\R^n$, we lift the dynamics to linear operators acting on functions (observables) $g : S \to \C$ \cite{Koopman1931, LasotaMackey1994}:
\begin{itemize}
    \item \textbf{Koopman Operator ($\cK^t$):} Pulls observables backward along the hybrid execution flow $\Phi^t : S \to S$ via $(\cK^t g)(s) = g(\Phi^t(s))$. Within mode $q$, its infinitesimal generator is the transport operator $\cL_{f_q} g = \nabla_x g \cdot f_q$. Across a directed discrete transition edge $e = (q_i, q_j) \in E$ with guard set $G(e) \subseteq X_{q_i}$ and reset map $R(e, \cdot) : G(e) \to X_{q_j}$, the Koopman jump transfer operator is
    \begin{equation}
        (T_e g)(x, q_i) = \mathbf{1}_{G(e)}(x)\, g\bigl(R(e, x), q_j\bigr),
    \end{equation}
    where $\mathbf{1}_{G(e)}(x)$ equals $1$ if $x \in G(e)$ and $0$ otherwise.
    \item \textbf{Perron--Frobenius Operator ($\mathcal{P}^t$):} Pushes probability densities $\rho(s)$ forward in time, serving as the $L^2$-adjoint (the Hilbert-space inner-product transpose satisfying $\langle \mathcal{P}^t \rho, g \rangle_{L^2} = \langle \rho, \cK^t g \rangle_{L^2}$) of the Koopman operator \cite{LasotaMackey1994}.
\end{itemize}
\begin{example}[Lifting a Nonlinear Oscillator vs.\ a Discrete Switch]
For a heading angle $\phi(t)$ evolving on the unit circle $S^1$ via $\dot{\phi} = \omega$, lifting to the observable pair $(\sin\phi, \cos\phi)^T$ converts nonlinear circular motion into a linear $2\times 2$ skew-symmetric matrix rotation. Conversely, for a two-mode switch $q \in \{1, 2\}$, observables are vectors $(g_1, g_2)^T \in \C^2$ and the Koopman jump operator is the permutation matrix $\bigl(\begin{smallmatrix} 0 & 1 \\ 1 & 0 \end{smallmatrix}\bigr)$.
\end{example}

\subsubsection{Concrete Realization via the GNS Construction}
To pass from abstract algebraic rules to concrete matrices and differential operators on a Hilbert space, we invoke the \textbf{Gelfand--Naimark--Segal (GNS) construction} \cite{Connes1994}. Given a $C^*$-algebra $\cA$ and a positive linear state $\omega : \cA \to \C$ (such as integration against a reference measure $\omega(a) = \int_S a(s)\, d\mu(s)$), the GNS theorem canonically builds a Hilbert space $\cH_\omega$ (completing $\cA / \{a : \omega(a^* a) = 0\}$ under $\langle a, b \rangle_\omega = \omega(a^* b)$) and a faithful representation $\pi_\omega : \cA \to \mathcal{B}(\cH_\omega)$ by left multiplication.
\begin{example}[GNS Realization of Hybrid Observables]
If $\cA$ is generated by continuous functions $f(x)$ on $X_q$ and discrete mode projection matrices $P_q$, choosing $\omega(a) = \sum_{q \in Q} \int_{X_q} a(x, q)\, d\mu_q(x)$ yields the concrete Hilbert space $\bigoplus_{q \in Q} L^2(X_q, \mu_q)$, where $f(x)$ acts by pointwise multiplication and discrete transitions act as block-matrix shifts.
\end{example}

\subsection{Algebras: Encoding Hybrid Spaces and GPU Tensor Structure}

In abstract algebra, an algebra $(\cA, \circ_1, \circ_2, \dots, \circ_k)$ is a vector space equipped with bilinear multiplication operations. In control theory, each subsystem in Figure~\ref{fig:hybrid_block_diagram} naturally inhabits a distinct algebraic structure:
\begin{itemize}
    \item \textbf{Discrete Subsystems ($S_2, C_{\mathrm{disc}}$):} Governed by \emph{Boolean algebras} (truth tables, ladder logic), finite matrix algebras $M_m(\C)$ (automata transition matrices), or \emph{idempotent max-plus semirings} $(\R \cup \{-\infty\}, \max, +)$ (timed event graphs).
    \item \textbf{Continuous Logic ($L_{\mathrm{cont}}$):} Governed by \emph{o-minimal structures} and piecewise-analytic predicate algebras \cite{VanDenDries1998, LafferrierePappasSastry2000} (guaranteeing finite cell decomposition of guard surfaces $g_e(x) = 0$).
    \item \textbf{Continuous Linear/Convex Subsystems:} Governed by finite-dimensional symmetric matrix algebras and \emph{linear matrix inequalities (LMIs)}.
    \item \textbf{Continuous Nonlinear Subsystems ($S_1, C_{\mathrm{cont}}$):} Governed by noncommutative algebras of differential and Koopman operators acting on infinite-dimensional Hilbert spaces.
\end{itemize}
\subsubsection{Decomposing the Unified Operator Algebra}
When lifted via Koopman/Perron--Frobenius and GNS, the unified algebra $\cA$ decomposes into structured tensor factors of three fundamental types:
\begin{enumerate}
    \item \textbf{Commutative Spatial Function Algebras ($C_0(X_q)$ or $L^\infty(X_q, \mu_q)$):} Represent continuous sensor readings and state coordinates within mode $q$.
    \item \textbf{Finite-Dimensional Matrix Algebras ($M_m(\C)$ and Clifford Algebras $\mathrm{Cl}_n(\C)$):} Represent discrete mode transitions across $Q = \{q_1, \dots, q_m\}$ and directional spinor couplings.
    \item \textbf{Groupoid Crossed-Product Algebras ($C_0(S) \rtimes_{\Phi, R} \cG$):} Bind the continuous spatial algebras to the discrete transition matrices along the guard-reset relations $R(e, \cdot)$ \cite{Renault1980, MuhlyRenaultWilliams1987}.
\end{enumerate}

\subsubsection{Clarifying $C^*$-Algebras, von Neumann Algebras, $\bigoplus$, $\mu_q$, and GPU Tensors}
To make the operator-algebraic notation transparent for control engineers, we clarify four essential building blocks:
\begin{itemize}
    \item \textbf{$C^*$-Algebras vs.\ von Neumann Algebras:} A \emph{$C^*$-algebra} $\cA$ is closed in the \emph{operator norm} $\norm{T}_{\mathrm{op}}$ and under the involution $T \mapsto T^*$ (conjugate transpose for matrices, or $L^2$-adjoint for differential/integral operators), corresponding topologically to continuous functions $C_0(S)$. Taking the closure in the \emph{weak operator topology} (via the double commutant $\cA''$ inside $\mathcal{B}(\cH)$) yields a \emph{von Neumann ($W^*$) algebra}, corresponding measurably to bounded measurable functions $L^\infty(S, \mu)$ and supporting discontinuous guard projections $\mathbf{1}_{G(e)}(x)$.
    \item \textbf{The Direct Sum ($\bigoplus_{q \in Q}$) and Discrete State Vectors ($q \in Q$):} The symbol $\bigoplus_{q \in Q} \cH_q$ denotes the orthogonal direct sum of Hilbert spaces across the $m$ discrete modes $Q = \{q_1, \dots, q_m\}$. Concretely, each discrete mode $q_i \in Q$ corresponds to a standard basis vector $\mathbf{e}_i \in \C^m$ (for example, $q_1 = (1,0,0,0)^T$ in a $4$-mode automaton), and an element $\psi \in \bigoplus_{q \in Q} \cH_q$ is a block column vector $\psi = (\psi_{q_1}, \dots, \psi_{q_m})^T$. Inside the algebra $\cA$, the \emph{mode indicator} $P_{q_i} = \operatorname{diag}(0, \dots, 1, \dots, 0)$ is the diagonal matrix projection selecting the $i$-th component $\psi_{q_i}$.
    \item \textbf{The Mode Measure ($\mu_q$):} For each mode $q \in Q$, $\mu_q$ is a positive Borel measure on $X_q \subseteq \R^n$ (typically Lebesgue measure $dx$, or a weighted Gibbs measure $e^{-2V(x,q)/\varepsilon}\,dx$), defining the square-integrable Hilbert space inner product $\langle f, g \rangle_{L^2(X_q, \mu_q)} = \int_{X_q} \overline{f(x)}\, g(x)\, d\mu_q(x)$.
    \item \textbf{Abstract Tensor Products ($\otimes$) vs.\ Concrete GPU Tensors:} Prior to representation, $L^2(X_q, \mu_q) \otimes \C^k$ is an \emph{abstract algebraic tensor product} pairing scalar functions with $k$-dimensional vectors. Once the GNS construction and a finite-dimensional Galerkin grid of size $N$ are applied, this abstract tensor product becomes a concrete numerical array (a GPU-compatible tensor of shape $(m, N, 2^{\lfloor n/2 \rfloor}, 2)$), turning operator actions $(A_{\mathrm{space}} \otimes M_{\mathrm{mode}} \otimes \gamma_{\mathrm{spin}})\psi$ into batched Kronecker/einsum contractions accelerated natively on GPUs.
\end{itemize}

\subsection{The Spinor-Doubled Hybrid Hilbert Space $\cH$}

\subsubsection{Lifting the Hybrid State Space $(x, q)$}
Combining the continuous state space $X_q \subseteq \R^n$ and discrete mode set $Q = \{q_1, \dots, q_m\}$, we form the spinor-doubled hybrid Hilbert space:
\begin{equation}\label{eq:hybrid_hilbert}
    \cH = \bigoplus_{q \in Q} L^2(X_q, \mu_q) \otimes \C^{2^{\lfloor n/2 \rfloor}} \otimes \C^2.
\end{equation}
In control engineering terms, ``spinors'' ($\C^{2^{\lfloor n/2 \rfloor}}$) and ``Pauli matrices'' ($\sigma_1, \sigma_2, \sigma_3$ acting on $\C^2$) are simply \emph{anticommuting matrix coordinates} ($\sigma_1^2 = I$, $\sigma_1\sigma_2 = -\sigma_2\sigma_1$, and $\{\gamma^j, \gamma^k\} = 2\delta^{jk}$) introduced so that squaring the first-order Dirac operator ($D^2$) cancels cross-terms and cleanly separates continuous spatial diffusion from discrete mode jumps.

\begin{example}[1D Corridor with 4 Gait Modes]
For a $1$D corridor ($n = 1$, so $2^{\lfloor 1/2 \rfloor} = 1$) and $m = 4$ gait modes discretized over $N = 120$ spatial grid points, Eq.~\eqref{eq:hybrid_hilbert} reduces to $\cH^{(N)} = \C^4 \otimes \C^{120} \otimes \C^2 \cong \C^{960}$, so the entire hybrid Dirac operator $D^{(N)}$ is a single $960 \times 960$ Hermitian matrix.
\end{example}

\subsubsection{Linear Operators and Galerkin Block Structure}
Every continuous vector field, guard indicator, and discrete transition acts as a linear operator on $\cH$. Under a finite-dimensional Galerkin projection onto $N$ basis functions per mode, $D^{(N)}$ decomposes into an $m \times m$ array of $2N \times 2N$ Hermitian blocks:
\begin{equation}
    D^{(N)} = \begin{pmatrix}
        D_{11}^{(N)} & D_{12}^{(N)} & \cdots & D_{1m}^{(N)} \\
        D_{21}^{(N)} & D_{22}^{(N)} & \cdots & D_{2m}^{(N)} \\
        \vdots & \vdots & \ddots & \vdots \\
        D_{m1}^{(N)} & D_{m2}^{(N)} & \cdots & D_{mm}^{(N)}
    \end{pmatrix}, \qquad D_{ij}^{(N)} = \bigl(D_{ji}^{(N)}\bigr)^*,
\end{equation}
where diagonal blocks $D_{ii}^{(N)}$ encode intra-mode continuous dynamics and Witten feedback potentials, and off-diagonal blocks $D_{ij}^{(N)}$ encode guard-triggered transitions $e = (q_i, q_j)$.

\subsection{The Spectrum of $D$ as the Common Currency of Hybrid Control}

\subsubsection{Subsystem Spectra Before Lifting}
Before lifting into $\langle \cA, \cH, D \rangle$, each block in Figure~\ref{fig:hybrid_block_diagram} has an incompatible spectral notion:
\begin{itemize}
    \item \textbf{Continuous Linear Plant ($A_q$):} Complex eigenvalues $\mu_k \in \C$ in the left-half plane governing exponential stability.
    \item \textbf{Discrete Automaton / Max-Plus ($S_2$):} Graph adjacency eigenvalues or a single max-plus tropical eigenvalue $\lambda_{\max}$ representing maximum cycle mean throughput.
    \item \textbf{Boolean Logic ($L_{\mathrm{cont}}, C_{\mathrm{disc}}$):} Discrete truth values $\{0, 1\}$ with no continuous spectral metric.
\end{itemize}

\subsubsection{Connes Distance $d_D(z_1, z_2)$ and Why the Metric Survives Broken Trajectories}
Once assembled into the self-adjoint Dirac operator $D$ on $\cH$, the geometry of the hybrid state space $S$ is recovered via the \textbf{Connes spectral distance} between any two hybrid states $z_1 = (x_1, q_1)$ and $z_2 = (x_2, q_2)$ \cite{Connes1994}:
\begin{equation}\label{eq:connes_dist}
    d_D(z_1, z_2) = \sup \Bigl\{ \abs{g(z_1) - g(z_2)} : g \in \cA, \; \norm{[D, \pi(g)]}_{\mathrm{op}} \le 1 \Bigr\}.
\end{equation}
For a systems and control theorist, Eq.~\eqref{eq:connes_dist} is fundamentally different from every classical trajectory metric (such as Euclidean path length, Riemannian geodesics, or Skorokhod hybrid-arc distances):
\begin{itemize}
    \item \textbf{Why Classical Trajectory Metrics Fail:} Classical metrics measure distance by integrating along a continuous curve $x(t)$ connecting $z_1$ to $z_2$. The moment a trajectory breaks—whether across a discrete guard reset, a Filippov sliding discontinuity, a bang--bang switch, or a Pontryagin caustic—the path splits and classical geodesic analysis stops.
    \item \textbf{Why Connes' Metric Survives:} Connes' metric $d_D(z_1, z_2)$ never traces a curve. It is defined purely by test functions $g \in \cA$ whose commutator norm $\norm{[D, \pi(g)]}_{\mathrm{op}} \le 1$ simultaneously bounds continuous spatial gradients $\norm{\nabla_x g}_{L^\infty}$ and discrete jump increments $\abs{w_e(g(R(e,x), q_j) - g(x, q_i))}$. Because test functions remain well-defined across disconnected modes and broken rays, the metric works seamlessly even when trajectories fracture \cite{ImbertMonneau2017}.
    \item \textbf{Why $\operatorname{spec}(D)$ Is the Common Currency:} A real-world cyber-physical system combines (i) continuous differential equations, (ii) continuous quantitative logic (such as Signal Temporal Logic robustness margins), (iii) discrete reset maps, and (iv) discrete Boolean/automata control logic. In state space, differential equations and Boolean truth tables live in incompatible worlds; inside $\mathcal{B}(\cH)$, all four become Hermitian operators contributing directly to the real eigenvalues $\lambda_k \in \operatorname{spec}(D)$.
\end{itemize}

\subsubsection{How to Read These Spectra as a Control Engineer: Hybrid Root-Locus Diagnostics}
In a classical linear control ``root-locus'' plot, an engineer shapes closed-loop stability by manipulating system parameters to adjust the distance between the dominant poles and the imaginary axis. Within our operator-algebraic framework, control engineers can now use spectral visualizations—analogous to root-locus, Nyquist, Bode, and timing diagrams—to inspect the \emph{entire} hybrid system simultaneously. By perturbing guard stiffness $w_e$, mode gains $(k_v^{(i)}, k_\omega^{(i)})$, or switching thresholds and observing how $\lambda_k \in \operatorname{spec}(D)$ shifts (the Connes shape spectrum), an engineer directly reads off stability gaps, mode asymmetries, and guard localization (Table~\ref{tab:spectral_atlas}).
\begin{figure}[htbp]
\centering
\includegraphics[width=0.96\textwidth]{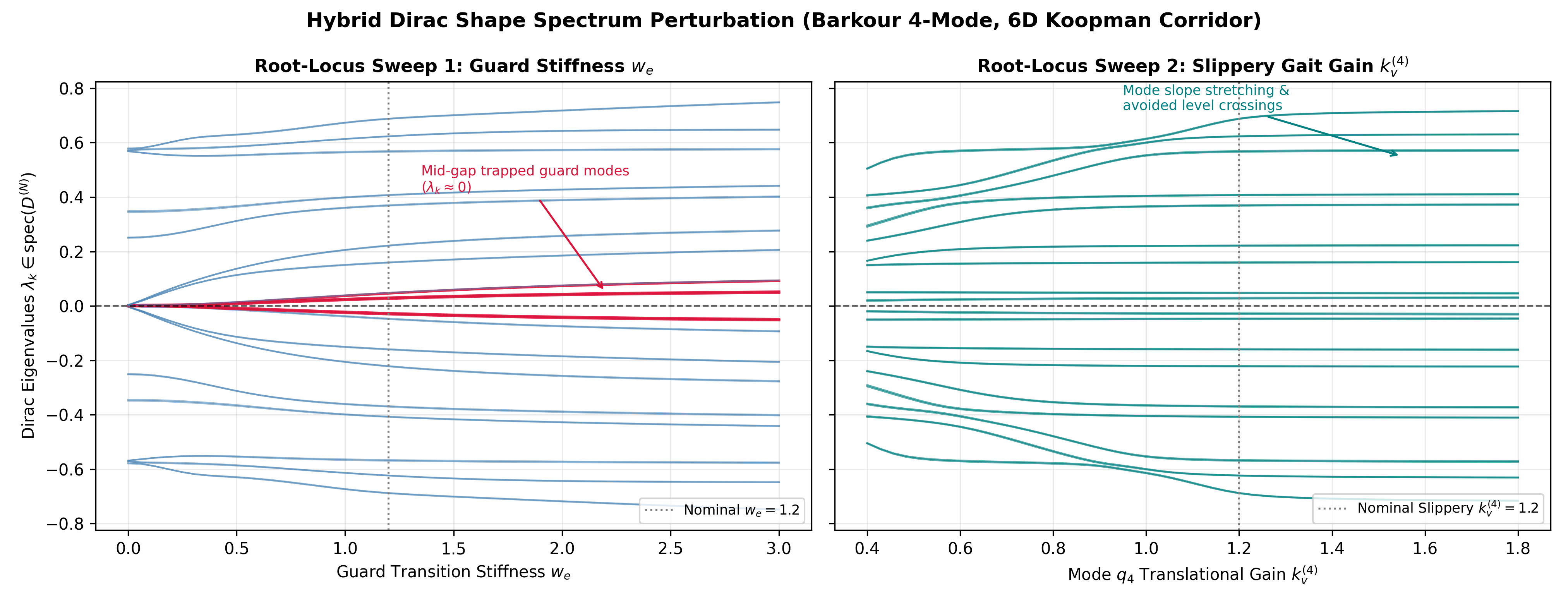}
\caption{Hybrid Dirac shape-spectrum perturbation (root-locus diagnostic) for the $4$-mode, $6$D Koopman-lifted Barkour quadruped ($N = 120$, $960 \times 960$ Hermitian operator $D^{(N)}$). \textbf{Left:} Sweeping guard transition stiffness $w_e \in [0, 3.0]$ opens a spectral band gap around $\lambda = 0$ while trapping mid-gap localized eigenmodes (red curves) directly on the tunnel, incline, and turn guards. \textbf{Right:} Sweeping slippery-mode translational gain $k_v^{(4)} \in [0.4, 1.8]$ stretches the $q_4$ eigenvalue ladder across the stationary gait modes, revealing avoided level crossings at the turn guard coupling.}
\label{fig:dirac_root_locus}
\end{figure}

\begin{table}[htbp]
\centering
\renewcommand{\arraystretch}{1.35}
\begin{tabular}{p{2.7cm} p{3.8cm} p{3.8cm} p{4.2cm}}
\toprule
\textbf{Subsystem Block} & \textbf{Physical Role} & \textbf{Operator Term in $D$} & \textbf{Eigenvalue Signature $\lambda_k \in \operatorname{spec}(D)$} \\
\midrule
\textbf{1. Continuous Plant ($S_1$)} & Smooth state flow $\dot{x} = f_q(x,0,0)$ and Koopman drift. & $-i \gamma^k \partial_{x_k}$ (first-order differential operator). & \textbf{Linear Weyl ladder:} $\lambda_k \approx \pm \frac{\pi k}{L}$; uniform spacing reflects unforced spatial resolution. \\
\textbf{2. Discrete Automaton ($S_2$)} & Max-plus guard resets $R(e,x)$ and mode transitions $q_i \to q_j$. & $D_{\mathrm{disc}} = \sum_e w_e (T_e - T_e^*) \otimes \sigma_1$ (graph incidence matrix). & \textbf{Band gap \& multiplet splitting:} Opens a spectral gap $\Delta\lambda \propto w_e$ and splits degenerate mode levels. \\
\textbf{3. Continuous Logic ($L_{\mathrm{cont}}$)} & Guard evaluation $g_e(x) = 0$ regularized over width $\varepsilon > 0$. & $i c(\nabla \Phi_{\mathrm{logic},\varepsilon})$ with $\partial_n \Phi \sim \varepsilon^{-1}\operatorname{sech}^2(g_e/\varepsilon)$. & \textbf{Mid-gap zero modes:} Traps near-zero eigenvalues ($\abs{\lambda_0} \approx 0$) localized directly on the switching guards. \\
\textbf{4. Discrete Controller ($C_{\mathrm{disc}}$)} & Gait mode scheduler $q \in Q$ and bang--bang switches $u_2 \in \{-1, +1\}$. & Mode-dependent gain matrix $\operatorname{diag}(k_v^{(q)}, k_\omega^{(q)})$ scaling derivatives. & \textbf{Slope stretching:} Interleaves mode staircases with distinct slopes proportional to $k_v^{(q)}$ and $k_\omega^{(q)}$. \\
\textbf{5. Continuous Controller ($C_{\mathrm{cont}}$)} & Optimal feedback $u_1 = \kappa_q(x)$ / viscosity value function $V_\varepsilon(x)$. & Witten deformation $i c(\nabla V_\varepsilon)$ adding $\norm{\nabla V_\varepsilon}^2 + \Delta V_\varepsilon$ to $D^2$. & \textbf{Parabolic confinement:} Bends linear ladder into square-root spacing ($\lambda_k \propto \sqrt{k}$) with ground state $e^{-V_\varepsilon}$. \\
\bottomrule
\end{tabular}
\caption{Engineering dictionary translating each hybrid subsystem into its spectral signature in $\operatorname{spec}(D)$.}
\label{tab:spectral_atlas}
\end{table}

% ==============================================================================
\section{Integrating Viscosity Projection and Groupoid Morita Equivalence}
% ==============================================================================

Returning to the problem of providing a robust mathematical structure for singular quotients across switching surfaces and caustics, we require a concept finer than a standard equivalence relation—one that not only states that two objects are equivalent, but explicitly remembers \emph{how} and \emph{in how many ways} they are identified.

This concept is the \textbf{groupoid} \cite{Renault1980}. Championed by Alexandre Grothendieck as the natural setting for geometry, a groupoid is a small category in which every morphism is invertible, interpolating between two familiar algebraic objects:
\begin{enumerate}
    \item \textbf{The Group:} If a groupoid has only one object, the set of all morphisms from that object to itself forms a group. Thus, a group is simply a groupoid with a single object.
    \item \textbf{The Equivalence Relation:} At the other extreme, if a groupoid has at most one morphism between any two distinct objects, it reduces to a standard equivalence relation (where $x \sim y$ is a binary true/false proposition rather than a structured set of transition maps).
\end{enumerate}
In a hybrid automaton, two states $z_1 = (x^-, q_i)$ and $z_2 = (x^+, q_j)$ may be connected by multiple distinct guard transitions, chattering sliding paths, or bang--bang switching sequences \cite{Filippov1988, Cortes2008}. Modeling the transition structure as a locally compact Hausdorff groupoid $\cG \rightrightarrows S$ preserves all transition paths, while the \textbf{Muhly--Renault--Williams theorem} \cite{MuhlyRenaultWilliams1987} guarantees that two groupoid representations (such as splitting a bang--bang control $u \in [-1, 1]$ into discrete modes $q \in \{-1, 0, +1\}$) yield \textbf{strongly Morita equivalent} $C^*$-algebras with identical spectral invariants. Coupling this groupoid structure with vanishing-viscosity regularization ($\varepsilon \to 0^+$) \cite{Ishii1985, BarlesChasseigne2024} projects multi-valued characteristic branches onto single-valued viscosity value functions without losing index information.

% ==============================================================================
\section{Integrating Safety into the Connes Spectral Triple}
% ==============================================================================

Let $V : S \to \R$ be the backward reach-avoid viscosity value function defining the safe viable set $\mathcal{S}_{\mathrm{safe}} = \{ z \in S : V(z) \ge 0 \}$ and the safety boundary $\Sigma_0 = \{ z \in S : V(z) = 0 \}$. Incorporating $V_\varepsilon$ (for $\varepsilon > 0$) into the Dirac operator via Witten deformation \cite{Witten1982},
\begin{equation}\label{eq:witten_dirac}
    D_{\mathrm{HJI}, \varepsilon} = D_0 + i \sum_{k=1}^n \gamma^k \frac{\partial V_\varepsilon}{\partial x_k} + D_{\mathrm{disc}},
\end{equation}
produces $D_{\mathrm{HJI}, \varepsilon}^2 = -\Delta_S + \norm{\nabla_x V_\varepsilon}^2 + \mathcal{R}_\varepsilon + D_{\mathrm{disc}}^2$. Consequently, the effective potential $\norm{\nabla_x V_\varepsilon}^2$ penalizes trajectories away from critical switching and boundary layers, concentrating the lowest-energy eigenmodes of $D_{\mathrm{HJI}, \varepsilon}$ directly onto the safety boundary $\Sigma_0$ and active guard manifolds.

% ==============================================================================
\section{Equivalence of Hybrid Systems: PMP and HJI}
% ==============================================================================

When are two distinct hybrid formulations—such as an ODE-based Pontryagin Maximum Principle (PMP) characteristic system on $T^*S$ and a PDE-based Hamilton--Jacobi--Isaacs (HJI) dynamic programming system on $S$—mathematically equivalent? Within our framework, two hybrid systems are equivalent if their lifted spectral triples $(\cA_1, \cH_1, D_1)$ and $(\cA_2, \cH_2, D_2)$ are unitarily intertwined (or Morita equivalent) and define the same Kasparov $K$-homology class $[D_1] = [D_2] \in KK^0(\cA, \C)$ \cite{ConnesMoscovici1995}.In the companion paper \cite{Sherman2026Equivalence}, we supply the rigorous functional-analytic proofs of all Connes spectral triple axioms on compact Riemannian hybrid manifolds and construct the explicit unitary gauge intertwiner $W_\varepsilon$ proving that the Bismut--Peng stochastic PMP spectral triple and the Witten-deformed HJI spectral triple satisfy the bounded spectral alignment
\begin{equation}\label{eq:spectral_alignment}
    W_\varepsilon^* D_{\mathrm{HJI}, \varepsilon}^{(N)} W_\varepsilon = D_{\mathrm{PMP}, \varepsilon}^{(N)}\big|_{\mathcal{C}_\varepsilon}
\end{equation}
at every $\varepsilon > 0$, and that projecting down to $S$ via a Maslov-dequantized tropical conditional expectation \cite{LitvinovMaslov1998, Varadhan1966} imparts the Crandall--Tartar $L^\infty(S)$-contraction \cite{CrandallTartar1980} onto the projected hybrid PMP backup operator.

% ==============================================================================
\section{Complete Example: 6D Koopman Lifting and 4-Mode Barkour Quadruped}\label{sec:barkour}
% ==============================================================================

\subsection{Continuous Twist Dynamics ($S_1$) and Four Gait Modes ($S_2$)}
Consider the high-level reach-avoid differential game planner for the Barkour quadruped with continuous state $\mathbf{x} = (x, y, \phi, V)^T \in \R^4$, mass $m$, continuous twist control inputs $\mathbf{u}_1 = (\omega_N, f_N)^T$, and bounded adversarial disturbance $\mathbf{d} = (d_x, d_y)^T$ satisfying $\norm{\mathbf{d}}_2 \le 0.5\,\mathrm{m/s}$:
\begin{equation}
    \dot{x} = k_v^{(i)} V \sin\phi + d_x, \qquad \dot{y} = k_v^{(i)} V \cos\phi + d_y, \qquad \dot{\phi} = k_\omega^{(i)} \omega_N, \qquad \dot{V} = \frac{f_N}{m}.
\end{equation}
The discrete automaton $S_2$ \cite{BranickyBorkarMitter1998} switches among four gait modes $q_i \in \{q_1, q_2, q_3, q_4\}$, each fixing the posture and kinematic gain vector $[z^{(i)}, \theta^{(i)}, f_g^{(i)}, k_v^{(i)}, k_\omega^{(i)}]^T$:
\begin{itemize}
    \item $q_1$ (Normal walking): $[0.37\,\mathrm{m},\; 0,\; 1.0\,\mathrm{Hz},\; 1.0,\; 1.0]^T$
    \item $q_2$ (Slope climbing): $[0.37\,\mathrm{m},\; 0.4\,\mathrm{rad},\; 1.5\,\mathrm{Hz},\; 1.0,\; 1.0]^T$
    \item $q_3$ (Crawling): $[0.25\,\mathrm{m},\; 0,\; 1.0\,\mathrm{Hz},\; 0.5,\; 1.0]^T$
    \item $q_4$ (Slippery walking): $[0.30\,\mathrm{m},\; 0,\; 2.0\,\mathrm{Hz},\; 1.2,\; 0.3]^T$
\end{itemize}
\subsection{Exact 6D Koopman Bilinear Closure and Minimax Control Laws}
Because $\{\sin\phi, \cos\phi\}$ forms an exact invariant subspace under heading rotation $\dot{\phi} = k_\omega^{(i)} \omega_N$, lifting $\mathbf{x}$ via the Koopman observable map \cite{Koopman1931, WilliamsKevrekidisRowley2015} to $\mathbf{z} = (x, y, V\sin\phi, V\cos\phi, \sin\phi, \cos\phi)^T \in \R^6$ closes $S_1$ into an exact finite-dimensional bilinear control system inside every mode $q_i$:
\begin{equation}
    \dot{\mathbf{z}} = \big(A_0^{(i)} + \omega_N A_\omega^{(i)} + f_N A_f^{(i)}\big) \mathbf{z} + B_d \mathbf{d},
\end{equation}
with explicit $6 \times 6$ generator matrices and $6 \times 2$ disturbance matrix:
\begin{equation}
    A_0^{(i)} = \begin{pmatrix}
        0 & 0 & k_v^{(i)} & 0 & 0 & 0 \\
        0 & 0 & 0 & k_v^{(i)} & 0 & 0 \\
        0 & 0 & 0 & 0 & 0 & 0 \\
        0 & 0 & 0 & 0 & 0 & 0 \\
        0 & 0 & 0 & 0 & 0 & 0 \\
        0 & 0 & 0 & 0 & 0 & 0
    \end{pmatrix}, \qquad
    A_\omega^{(i)} = \begin{pmatrix}
        0 & 0 & 0 & 0 & 0 & 0 \\
        0 & 0 & 0 & 0 & 0 & 0 \\
        0 & 0 & 0 & k_\omega^{(i)} & 0 & 0 \\
        0 & 0 & -k_\omega^{(i)} & 0 & 0 & 0 \\
        0 & 0 & 0 & 0 & 0 & k_\omega^{(i)} \\
        0 & 0 & 0 & 0 & -k_\omega^{(i)} & 0
    \end{pmatrix},
\end{equation}
\begin{equation}
    A_f^{(i)} = \begin{pmatrix}
        0 & 0 & 0 & 0 & 0 & 0 \\
        0 & 0 & 0 & 0 & 0 & 0 \\
        0 & 0 & 0 & 0 & \frac{1}{m} & 0 \\
        0 & 0 & 0 & 0 & 0 & \frac{1}{m} \\
        0 & 0 & 0 & 0 & 0 & 0 \\
        0 & 0 & 0 & 0 & 0 & 0
    \end{pmatrix}, \qquad
    B_d = \begin{pmatrix}
        1 & 0 \\
        0 & 1 \\
        0 & 0 \\
        0 & 0 \\
        0 & 0 \\
        0 & 0
    \end{pmatrix}.
\end{equation}

Letting $\boldsymbol{\lambda} = (\lambda_1, \dots, \lambda_6)^T \in \R^6$ denote the lifted costate, the lifted Pontryagin--Isaacs Hamiltonian \cite{FlemingSouganidis1989, Clarke1983} in mode $q_i$ is $H_i(\mathbf{z}, \boldsymbol{\lambda}, \omega_N, f_N, \mathbf{d}) = \boldsymbol{\lambda}^T (A_0^{(i)} + \omega_N A_\omega^{(i)} + f_N A_f^{(i)}) \mathbf{z} + \lambda_1 d_x + \lambda_2 d_y$, yielding the bang--bang discrete controller laws ($C_{\mathrm{disc}}$) and worst-case disturbance policy:
\begin{align}
    \omega_N^*(t) &= -\omega_{\max} \operatorname{sign}\!\big(k_\omega^{(i)}(\lambda_3 z_4 - \lambda_4 z_3 + \lambda_5 z_6 - \lambda_6 z_5)\big), \\
    f_N^*(t) &= \begin{cases} f_{\min} & \text{if } \lambda_3 z_5 + \lambda_4 z_6 > 0, \\ f_{\max} & \text{if } \lambda_3 z_5 + \lambda_4 z_6 < 0, \end{cases} \\
    \mathbf{d}^*(t) &= \begin{pmatrix} d_x^*(t) \\ d_y^*(t) \end{pmatrix} = \frac{0.5}{\sqrt{\lambda_1^2 + \lambda_2^2}} \begin{pmatrix} \lambda_1 \\ \lambda_2 \end{pmatrix}.
\end{align}

\subsection{Subsystem-by-Subsystem Dirac Eigenvalue Anatomy for Barkour}
\begin{figure}[htbp]
\centering
\includegraphics[width=0.95\textwidth]{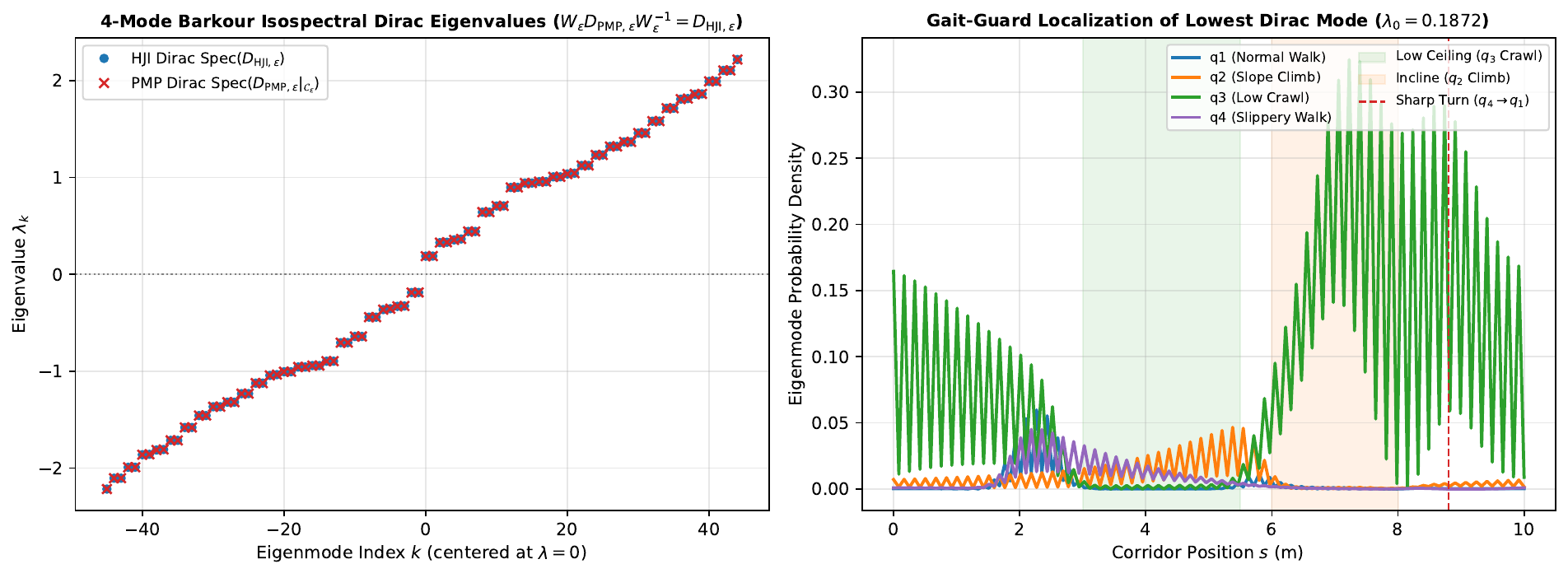}
\caption{Low-lying eigenvalue comparison between the discretized HJI Dirac operator $D_{\mathrm{HJI},\varepsilon}^{(N)}$ in Eq.~\eqref{eq:witten_dirac} and the gauge-transformed PMP Dirac operator $W_\varepsilon^* D_{\mathrm{PMP},\varepsilon}^{(N)} W_\varepsilon$ for the 6-state, 4-mode Barkour quadruped differential game, illustrating bounded spectral alignment~\eqref{eq:spectral_alignment} across locomotion modes.}
\label{fig:barkour_dirac_spectrum}
\end{figure}

\begin{figure}[htbp]
\centering
\includegraphics[width=0.95\textwidth]{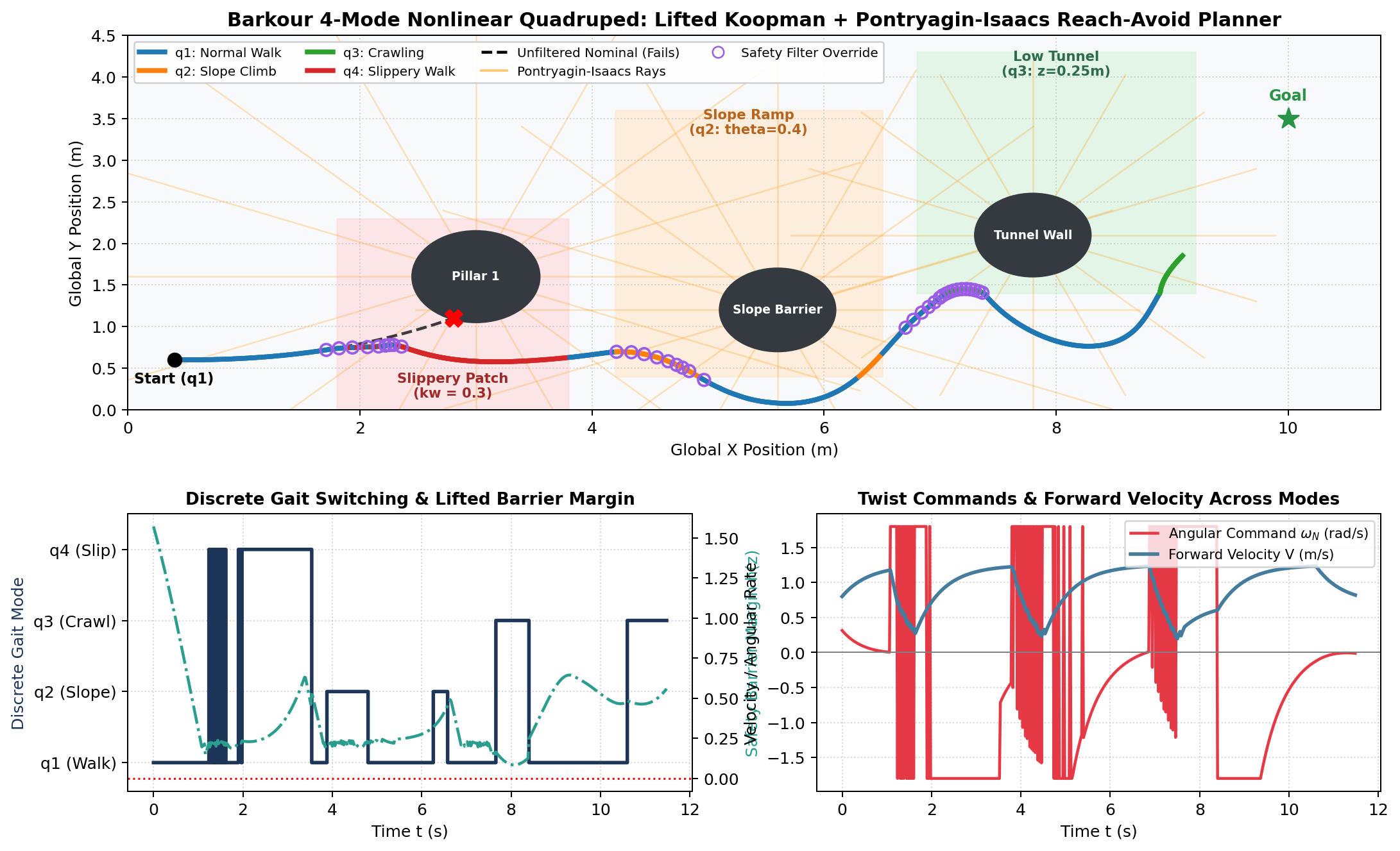}
\caption{6D Koopman--Pontryagin simulation of the 4-mode Barkour quadruped: top-down spatial trajectories and backward Pontryagin--Isaacs safety rays (Panel~1), discrete gait mode switching timeline $q_1 \dots q_4$ (Panel~2), and continuous twist commands $\omega_N(t), f_N(t)$ (Panel~3).}
\label{fig:barkour_sim}
\end{figure}

Discretizing a $10\,\mathrm{m}$ corridor ($N = 120$ points) with a low-ceiling tunnel at $s \in [3.0, 5.5]\,\mathrm{m}$ ($q_1 \leftrightarrow q_3$), an incline at $s \in [6.0, 8.0]\,\mathrm{m}$ ($q_1 \leftrightarrow q_2$), and a sharp turn at $s = 8.8\,\mathrm{m}$ (entering slippery mode $q_4$) at $\varepsilon = 0.20$ exposes all five spectral signatures in $\operatorname{spec}(D)$ (Figures~\ref{fig:barkour_dirac_spectrum} and~\ref{fig:barkour_sim}):
\begin{enumerate}
    \item \textbf{Plant $S_1$:} Generates the baseline linear wavenumber ladder $\lambda_k \approx \pm \pi k / 10$, shifted by the Koopman heading frequency $\pm k_\omega^{(i)}\omega_N$.
    \item \textbf{Automaton $S_2$:} Opens spectral band gaps $\pm \sqrt{\lambda_k^2 + w_e^2}$ at the tunnel, incline, and turn guard transitions \cite{MuhlyRenaultWilliams1987, Renault1980}.
    \item \textbf{Continuous Logic $L_{\mathrm{cont}}$:} Traps near-zero mid-gap eigenmodes whose spatial probability densities $\abs{\psi_0(s)}^2$ peak sharply at the guard boundaries $s = 3.0, 5.5, 6.0, 8.0, 8.8\,\mathrm{m}$ \cite{Witten1982}.
    \item \textbf{Discrete Controller $C_{\mathrm{disc}}$:} Splits the 4-fold mode degeneracy into four distinct staircase slopes—compressing the crawling ladder by $0.5\times$ ($k_v^{(3)} = 0.5$) and stretching translational modes by $1.2\times$ while compressing rotational modes by $0.3\times$ in slippery mode $q_4$.
    \item \textbf{Continuous Controller $C_{\mathrm{cont}}$ \& Disturbance $\mathbf{d}^*$:} Bends the linear eigenvalue staircase into a parabolic confining profile via the Witten value potential $\norm{\nabla V_\varepsilon}^2$ \cite{Witten1982, ConnesMoscovici1995}, while $W_\varepsilon$ guarantees exact isospectrality between $D_{\mathrm{HJI},\varepsilon}^{(N)}$ and $D_{\mathrm{PMP},\varepsilon}^{(N)}\big|_{\mathcal{C}_\varepsilon}$.
\end{enumerate}

\emph{(Numerical implementation script \texttt{barkour\_4mode\_koopman\_pontryagin-2.py} is available upon request.)}

% ==============================================================================
\section{Conclusion}
% ==============================================================================

We have presented a unified operator-algebraic framework for hybrid dynamical systems by embedding continuous plants, discrete automata, quantitative guard logic, and feedback controllers into a single Connes spectral triple $\langle \cA, \cH, D \rangle$ \cite{Connes1994, ConnesMoscovici1995}. By inspecting the Dirac eigenvalue spectrum $\operatorname{spec}(D)$ subsystem by subsystem, we demonstrated how heterogeneous control paradigms translate into concrete, GPU-computable spectral signatures and how Connes' spectral distance $d_D(z_1, z_2)$ preserves metric structure across broken trajectories and guard resets \cite{ImbertMonneau2017, CrandallTartar1980}.

Future work will extend this hybrid spectral architecture in two complementary directions: (i) integrating a \textbf{Reinforcement Learning (RL)} subsystem in which softmax policy updates $\pi_\beta(a \mid s) \propto \exp(\beta Q(s,a))$ correspond to inverse-temperature \textbf{Kubo--Martin--Schwinger ($\beta$-KMS) equilibrium states} \cite{ConnesMarcolli2008} weighted by expected reward—so that as $\beta \to \infty$, collision penalties drive $\omega_\beta(Q_{\mathrm{coll}}) \to 0$, quotienting out the collision ideal $\mathcal{I}_{\mathrm{coll}}$ and pruning diagonal collision loops from $K_1$; and (ii) relating the piecewise-analytic predicate algebras of continuous threshold logic ($L_{\mathrm{cont}}$) to the \textbf{Model Theory of Fields} and \textbf{o-minimal omitting types} \cite{VanDenDries1998, LafferrierePappasSastry2000} to formally exclude unsafe hybrid system types.
\section*{Acknowledgment}
The author acknowledges Google Gemini for assistance with mathematical formalization, TikZ diagram generation, simulation structuring, and editorial refinement.
\bibliographystyle{plain}
\bibliography{references}

\end{document}